\documentclass[12pt]{article}

\usepackage[english]{babel}
\usepackage[utf8]{inputenc}
\usepackage{mathtools}
\usepackage{graphicx}
\usepackage[colorinlistoftodos]{todonotes}
\usepackage[margin=0.9in]{geometry}
\usepackage{multicol}
\usepackage{amssymb}
\usepackage{amsmath}
\usepackage{mathabx}
\usepackage{physics}
\usepackage{slashed}
\usepackage[linktoc=page,hypertexnames=false,hidelinks]{hyperref}
\usepackage{csquotes}
\usepackage{tikz-cd}
\usepackage{tikz}
\usepackage{amssymb}

\numberwithin{equation}{section}

\begin{document}
	\begin{titlepage}
		\rightline{}
		\rightline{\today} 
		\rightline{MIT-CTP/6199} 
		\begin{center}
	\vskip 1.1cm
	{\Large \bf {The Dilaton Theorem with Arbitrary Local Coordinates}}
	\vskip 1.4cm
			
	{Raji Ashenafi Mamade} 
			
			\vskip 1cm
           {\it   Center for Theoretical Physics -- a Leinweber Institute, 
			\\
				Massachusetts Institute of Technology, \\
				Cambridge, MA 02139, USA}\\
            
			\vskip .4cm
			raji@mit.edu

			\vskip 1.6cm
		\end{center}

		\begin{quote} 	
			
			\centerline{\textbf{Abstract}} 
			\bigskip
			We establish the dilaton theorem in string theory using a general family of local coordinates to insert the non-primary dilaton vertex operator on Riemann surfaces. The insertion into string amplitudes computes the relative first Chern number of an appropriate
$U(1)$-bundle, a number equal to the Euler characteristic
of the punctured Riemann surface.  We also resolve the apparent sign discrepancy between the
bosonic and superstring ghost-dilatons by tracing the sign
reversal in the $(0,0)$ picture to a BRST-exact contribution.

			\medskip

		\end{quote} 
		\vfill
		\setcounter{footnote}{0}
		
		\setcounter{tocdepth}{2}  
		
	\end{titlepage}
		
	\baselineskip 17pt

	\tableofcontents

 \section{Introduction}\label{sec:introduction}
In string theory, the dilaton theorem is a Ward identity stating that the insertion of a zero-momentum ghost-dilaton operator in a scattering amplitude of physical states has the effect of shifting the string coupling constant. The ghost-dilaton operator $D(z,\bar z)$ in bosonic string theory is given by
\begin{equation}\label{eq:ghost-dilaton}
    D(z,\bar z) = \tfrac{1}{2}\bigl(c\,\partial^2 c - \bar{c}\,\bar{\partial}^2\bar{c}\bigr)\, ,
\end{equation}
corresponding to the state $|D\rangle = (c_1 c_{-1} - \bar{c}_1 \bar{c}_{-1})|0\rangle$. It is BRST-closed, $Q_B\ket{D} = 0$, and can be written formally as
\begin{equation}\label{eq:brst-primitive}
    |D\rangle = -Q_B |\chi\rangle \, , \qquad |\chi\rangle = -c_0^- |0\rangle = -\tfrac{1}{2}\bigl(\partial c - \bar{\partial}\bar{c}\bigr)(0)|0\rangle \, .
\end{equation}
The state $|D\rangle$ belongs to the closed-string state space, as it satisfies the subsidiary conditions $(b_0-\bar b_0)|D\rangle = 0$ and $(L_0-\bar L_0)|D\rangle = 0$. While formally $Q_B$-exact, it is nontrivial in the closed string (semi-relative) BRST cohomology because $|\chi\rangle$ does not belong to the state space ($(b_0-\bar b_0)|\chi\rangle \neq 0$)~\cite{Bergman:1994qq}. For the string field theory action, the theorem states that there is a nonlinear field redefinition of the string fields whose effect is the same as changing the string coupling constant~\cite{Bergman:1994qq}.

Because the ghost-dilaton is not a conformal primary of dimension $(0,0)$, inserting it on a Riemann surface requires a choice of local coordinate around its insertion point. With local coordinates induced by a metric on the Riemann surface, it was shown that its insertion is equivalent to integrating the curvature of the metric, which, together with the boundary geodesic curvature from the $\chi$-state insertion, gives the Euler characteristic of the surface via the Gauss--Bonnet theorem~\cite{Polchinski:1988jq,Bergman:1994qq}. Although the theorem was proven using metric-induced coordinates,
it was argued in~\cite{Bergman:1994qq} that the proof should be
extended to a general family of local coordinates. In~\cite{Nelson:1988ic,Distler:1990mt}, using local coordinates that are \textit{patchwise holomorphic} in the moduli, the dilaton theorem was recovered via the \v{C}ech cohomology of the Riemann surface. Here, we give a more general proof that makes no special assumptions on the local coordinates. 

In this short paper, we show that the phases of arbitrary local coordinates are naturally described by a circle bundle over the Riemann surface. In this framework, a general local-coordinate prescription defines a $U(1)$ connection potential on the circle bundle: the bulk dilaton insertion yields its curvature, while the boundary $\chi$-state insertion gives the connection potential relative to a prescribed boundary trivialization. Together, these two contributions evaluate to (minus) the relative first Chern number of the circle bundle. Allowing arbitrary local coordinates is important for proving the dilaton theorem in string field theory (SFT) beyond special vertex choices, since the local coordinates defining the string vertices are not necessarily metric-induced and are, in general, non-holomorphic in the moduli.

In superstring theory, the NS--NS dilaton operator in the
standard $(-1,-1)$ picture is~\cite{Mamade:2025jbs}
\begin{equation}\label{eq:super-dilaton}
  D^{(-1,-1)}(z,\bar{z}) = c\,\partial\xi\, e^{-2\phi}\,\bar{\eta}\bar{c}
    - \eta c\,\bar{c}\,\bar{\partial}\bar{\xi}\, e^{-2\bar{\phi}}\,.
\end{equation}
Applying picture-raising operators, we obtain the picture $(0,0)$ operator~\cite{Sen:2026}
\begin{equation}\label{eq:super-dilaton-00}
  D^{(0,0)}(z,\bar{z}) = -\tfrac{1}{2}\bigl(c\,\partial^2 c - \bar{c}\,\bar{\partial}^2\bar{c}\bigr) + \cdots\,,
\end{equation}
where the dots denote terms containing superghosts. A puzzle has arisen regarding the sign difference relative to the bosonic ghost-dilaton~\eqref{eq:ghost-dilaton}. We show that, in fact, this sign difference arises from a BRST-exact term. We also give a representative for the ghost-dilaton that simplifies the analysis of dilaton insertions in superstring amplitudes.

The rest of the paper is organized as follows. In Section~\ref{sec:amplitude}, we review the insertion of the ghost-dilaton in string amplitudes. In Section~\ref{sec:connection}, we show how the dilaton insertion encodes geometric data on the circle bundle over the Riemann surface. Finally, in Section~\ref{sec:superstring}, we discuss the superstring ghost-dilaton and its sign in the $(0,0)$ picture.

\paragraph{Note added.}
While this manuscript was being finalized, F{\i}rat~\cite{Firat:2026} informed us of independent work addressing dilaton insertion in bosonic string theory. We thank him for coordinating the arXiv submission.
\section{The dilaton insertion in a string amplitude}\label{sec:amplitude}

In this section, we follow~\cite{Sen:2024nfd,Belopolsky:1997} to show that inserting a zero-momentum ghost-dilaton $D$ into an on-shell string amplitude is equivalent to inserting $D$ in the bulk away from the punctures and $\chi$ on the boundaries of discs around the punctures. Writing the insertion in this way is particularly useful because it generalizes directly to the interaction vertices of string field theory.

The $g$-loop, $n$-point on-shell amplitude of the BRST-invariant operators $V_1, \dots, V_n$, which requires no choice of local coordinates when they are primaries of weight $(0,0)$, is given by
\begin{equation}\label{eq:amplitude}
    A(V_1, \dots, V_n) \equiv \int_{\mathcal{M}_{g,n}} \Omega^{g,n}_{6g-6+2n}(V_1, \dots, V_n)\,.
\end{equation}
Here, $\mathcal{M}_{g,n}$ is the moduli space of genus-$g$, $n$-punctured Riemann surfaces (with $2g-2+n > 0$), and $\Omega^{g,n}_{6g-6+2n}$ is a top form on $\mathcal{M}_{g,n}$ given by the correlator of the vertex operators with appropriate insertions of the antighosts. The corresponding amplitude with an additional ghost-dilaton insertion is
\begin{equation}\label{eq:dilaton-amplitude}
    A_D(V_1, \dots, V_n) \equiv \int_{\mathcal{M}_{g,n+1}} \Omega^{g,n+1}_{6g-4+2n}(V_1, \dots, V_n, D)\,,
\end{equation}
where the ghost-dilaton $D$ is inserted using a local coordinate defined up to a phase.

To isolate the regions where the dilaton approaches one of the $n$ external punctures, we equip each puncture on the underlying $n$-punctured surface $\Sigma_{g,n}$ with a local coordinate (depending only on $\Sigma_{g,n} \in \mathcal{M}_{g,n}$) such that the corresponding open unit discs $D_i$ ($i = 1, \dots, n$) do not overlap. Let $\mathcal{F}^{(D)}_{g,n+1} \subset \mathcal{M}_{g,n+1}$ denote the region of moduli space in which the dilaton lies inside one of the discs $D_i$, and let $\mathcal{K}^{(D)}_{g,n+1} = \mathcal{M}_{g,n+1} \setminus \mathcal{F}^{(D)}_{g,n+1}$ be its complement. This near-degeneration region $\mathcal{F}^{(D)}_{g,n+1}$ can be described by plumbing $\Sigma_{g,n}$ (with the corresponding disc $D_i$ excised) to a three-punctured sphere that carries the dilaton insertion and the $i$-th puncture~\cite{Sen:2024nfd}.

Although phases for the local coordinates cannot be defined globally over $\mathcal{M}_{g,n+1}$, it was shown in~\cite{Bergman:1994qq} that one can define a phase for the dilaton's local coordinate over the near-degeneration region $\mathcal{F}^{(D)}_{g,n+1}$. This is achieved by plumbing a three-punctured sphere on which the phases of the local coordinates are well defined. In turn, this allows the insertion of the state $\chi$ satisfying $D = -Q_B \chi$ and renders the integrand an exact form on $\mathcal{F}^{(D)}_{g,n+1}$~\cite{Sen:1994kx,Belopolsky:1994bj}. For generic external momenta, we may choose representatives
$V_i=c\bar c\,W_i$, with $W_i$ a matter primary of weight
$(1,1)$~\cite[Sec.~3.1]{Sen:2024nfd}. We can then apply
Stokes' theorem using $\partial\mathcal{F}^{(D)}_{g,n+1}
= -\partial\mathcal{K}^{(D)}_{g,n+1}$, since the boundary
contribution from the degeneration in which the dilaton
approaches an external puncture vanishes for such
representatives~\cite[Sec.~5.7, footnote~12]{Sen:2024nfd}. We then write the amplitude~\eqref{eq:dilaton-amplitude} as
\begin{equation}\label{eq:stokes_moduli}
\begin{split}
    A_D(V_1, \dots, V_n) &= \int_{\mathcal{K}^{(D)}_{g,n+1}} \Omega^{g,n+1}_{6g-6+2n+2}(V_1, \dots, V_n, D) \\
    &\quad + \int_{\partial\mathcal{K}^{(D)}_{g,n+1}} \Omega^{g,n+1}_{6g-6+2n+1}(V_1, \dots, V_n, \chi)\,.
\end{split}
\end{equation}

On $\mathcal{K}^{(D)}_{g,n+1}$, the puncture carrying $D$ (and $\chi$ on $\partial\mathcal{K}^{(D)}_{g,n+1}$) stays away from the other $n$ punctures, so the rest of the moduli can be chosen independently of the dilaton position. This means $\mathcal{K}^{(D)}_{g,n+1}$ is a fiber bundle over $\mathcal{M}_{g,n}$ with fiber  $\Sigma_{g,n} \setminus \cup_i D_i$ representing the space of positions of the dilaton puncture. Moreover, the Schiffer variation and antighost insertion corresponding to the dilaton position are supported only at $D$ and $\chi$ insertions~\cite{Bergman:1994qq}.

Let $z$ be an ambient complex coordinate on a patch of $\Sigma \equiv \Sigma_{g,n} \setminus \cup_i D_i$, and let $w$ be the local coordinate around the dilaton puncture $P$ at $u = z(P)$ (with $w = 0$ at $P$), expanded as
\begin{equation}\label{prescription}
z = h(w; u, \bar{u}) = u + a(u, \bar{u}) w + \tfrac{1}{2} b(u, \bar{u}) w^2 + \cdots \, ,
\end{equation}
where $a(u,\bar{u}), b(u,\bar{u}), \dots$ are smooth functions of $(u,\bar{u})$, and $a(u,\bar u) \neq 0$. Acting with the antighost insertions associated with the dilaton position on $D$ and $\chi$ reduces them to c-number forms $\Omega_2(D)$ and $\Omega_1(\chi)$~\cite{Bergman:1994qq,Sen:2024nfd},
\begin{equation}\label{eq:omega_explicit}
\Omega_2(D) = \frac{1}{2\pi i} \dd u 
\wedge \dd \bar u\left[ \frac{\partial}{\partial \bar u}(\frac{b}{2a^2}) + \frac{\partial}{\partial u}(\frac{\bar b}{2\bar a^2})\right],
\end{equation}
and 
\begin{equation}\label{eq:chi_explicit}
\Omega_1(\chi) = \frac{1}{2\pi i}\left[- \frac{1}{2} \dd \ln\frac{a}{\bar{a}} + \frac{b}{2a^2}\dd u - \frac{\bar b}{2\bar a^2}\dd \bar u\right] .
\end{equation}
Note that on any region where the local coordinates are chosen holomorphically in $u$, i.e., $a(u,\bar{u}) = a(u)$, $b(u,\bar{u}) = b(u)$, $\dots$, we have $\Omega_2(D) = -\dd\Omega_1(\chi) = 0$. Such holomorphic choices cannot, in general, be made globally. This global obstruction was used by Distler and Nelson~\cite{Distler:1990mt} to prove the dilaton theorem via \v{C}ech cohomology.

The $(n+1)$-point form therefore factorizes into the $n$-point form and a two-form $\Omega_2(D)$ on the fiber~\cite{Bergman:1994qq},
\begin{equation}\label{eq:factorization}
\Omega^{g,n+1}_{6g-6+2n+2}(V_1, \dots, V_n, D) = \Omega^{g,n}_{6g-6+2n}(V_1, \dots, V_n) \wedge \Omega_2(D)\,,
\end{equation}
with an analogous factorization involving a one-form $\Omega_1(\chi)$ on the boundary, yielding
\begin{equation}\label{eq:amplitude-factor}
A_D(V_1, \dots, V_n) = \int_{\mathcal{M}_{g,n}} \Omega^{g,n}_{6g-6+2n}(V_1, \dots, V_n) \left( \int_{\Sigma_{g,n} \setminus \bigcup_i D_i} \Omega_2(D) - \sum_i \oint_{\partial D_i} \Omega_1(\chi) \right)\,,
\end{equation}
where each $\partial D_i$ is oriented counterclockwise around the $i$-th puncture.

This gives the on-shell string amplitude with a dilaton insertion. In string field theory, one directly prescribes inserting $D$ outside the coordinate discs $D_i$ of the $n$-point string vertices and $\chi$ on their boundaries $\partial D_i$. Since the moduli of $\Sigma_{g,n}$ and the local coordinates around the $n$ punctures are again independent of the positions of $D$ and $\chi$, the same fibration structure and factorization of forms hold. We now turn to the study of the universal factor shown in parentheses in~\eqref{eq:amplitude-factor}.

\section{Geometry of the dilaton insertion}\label{sec:connection}
In this section, we study the transformation properties of~\eqref{eq:omega_explicit} and~\eqref{eq:chi_explicit} to identify the bulk dilaton insertion with the curvature of a connection and the boundary $\chi$ insertion with its boundary contribution given a preferred trivialization. Together, these compute the Euler characteristic.

Note that we can write the differential forms \eqref{eq:omega_explicit} and \eqref{eq:chi_explicit} as
\begin{equation}\label{eq:omega_connection}
\Omega_2(D) = -\frac{1}{2\pi i} \dd A \, , \qquad \Omega_1(\chi) = -\frac{1}{2\pi i}\left(\tfrac{1}{2} \dd \ln\frac{a}{\bar{a}} - A\right) ,
\end{equation}
where we have defined the dilaton connection one-form $A$,
\begin{equation}\label{localconnection}
A \equiv q\dd u - \bar{q}\dd \bar{u} \, , \qquad q \equiv \frac{b}{2a^2} \, .
\end{equation}
Introducing the phase $\theta_a$ of $a$ via $a = |a|e^{i\theta_a}$, we have
\begin{equation*}
    \frac{a}{\bar{a}} = e^{2i\theta_a}\,, \qquad \tfrac{1}{2} \dd \ln\frac{a}{\bar{a}} = i\dd \theta_a\,,
\end{equation*}
and thus
\begin{equation}\label{eq:omega1_phase}
    \Omega_1(\chi) = -\frac{1}{2\pi i}(i\dd \theta_a - A)\,.
\end{equation}
Notice that locally $\Omega_2(D) = -\dd\Omega_1(\chi)$. However, $\Omega_1(\chi)$ depends on the choice of local-coordinate phase and is therefore not globally well-defined. Under a position-dependent phase rotation of the local coordinate, $w = e^{i\beta}\tilde{w}$, the expansion~\eqref{prescription} implies $a \to e^{i\beta}a$ and $b \to e^{2i\beta}b$. This shifts $\theta_a \to \theta_a + \beta$ while leaving $q$, and hence $A$ and $\Omega_2(D)$, invariant. By~\eqref{eq:omega1_phase} we obtain
\begin{equation}
    \Omega_1(\chi) \to \Omega_1(\chi) - \frac{\dd\beta}{2\pi}\,.
\end{equation}

\subsection{The dilaton connection}

For a metric-induced local coordinate, $\dd A$ is the curvature of the metric and $\Omega_1(\chi)$ is the geodesic curvature of the boundary, up to normalization factors and signs~\cite{Bergman:1994qq}. Here, we would like to understand the geometry of a general family of local coordinates. To this end, let us consider how the forms above transform under a holomorphic change of ambient surface coordinates $z \mapsto \tilde{z}$:
\begin{equation}\label{eq:chart-change}
\tilde{z} = f(z) \, .
\end{equation}
Given $u = z(P)$, we write $\tilde{u} = \tilde{z}(P) = f(u)$. Writing $\tilde{z} = \tilde{h}(w; \tilde{u}, \tilde{\bar{u}})$, the relation $\tilde{z} = f(z)$ implies $\tilde{h}(w; \tilde{u}, \tilde{\bar{u}}) = f\big(h(w; u, \bar{u})\big)$. Expanding around $w = 0$, we obtain
\begin{equation}\label{eq:a_trans}
\tilde{a} = \left.\frac{\partial \tilde{h}}{\partial w}\right|_{w=0} = f'\big(h(0; u, \bar{u})\big) \left.\frac{\partial h(w; u, \bar{u})}{\partial w}\right|_{w=0} = f'(u) a \, ,
\end{equation}
and
\begin{equation}\label{eq:b_trans}
\tilde{b} = \left.\frac{\partial^2 \tilde{h}}{\partial w^2}\right|_{w=0} = f''(u) a^2 + f'(u) b \, ,
\end{equation}
where the prime on $f$ denotes the derivative with respect to its argument. Consequently, $q$ transforms as
\begin{equation}\label{eq:q_trans}
\tilde{q} = \frac{\tilde{b}}{2\tilde{a}^2} = \frac{q}{f'} + \frac{f''}{2(f')^2} = \frac{1}{f'}\left(q + \frac{1}{2}\frac{\partial}{\partial u}\ln f'\right) \, .
\end{equation}
Using $\tilde{u} = f(u)$ and $\dd \tilde{u} = f'(u)\dd u$, we find for $\tilde{A} = \tilde{q}\dd \tilde{u} - \tilde{\bar{q}}\dd \tilde{\bar{u}}$:
\begin{align}\label{eq:A_trans}
\tilde{A} &= A + \frac{1}{2}\left[\frac{\partial}{\partial u}(\ln f')\dd u - \frac{\partial}{\partial \bar{u}}(\ln \bar{f}')\dd \bar{u}\right] = A + \frac{1}{2} \dd \ln\frac{f'}{\bar{f}'} \, ,
\end{align}
where in the last step we used the holomorphicity of $f'$. Defining the phase factor $g \in U(1)$ by
\begin{equation}\label{gphase}
    g \equiv \frac{f'}{|f'|} = e^{i\theta_{f'}}\,, \qquad \frac{f'}{\bar{f}'} = g^2 = e^{2i\theta_{f'}}\,,
\end{equation}
we see that only the phase $\theta_{f'}$ of $f'$ enters the transformation:
\begin{equation}\label{eq:A_U1}
    \tilde{A} = A + \dd\ln g = A + g^{-1}\dd g = A + i\dd\theta_{f'}\,.
\end{equation}
We thus see that the dilaton connection $A$ transforms as a $U(1)$ connection. In the case of a metric-induced coordinate, this reduces to the Levi-Civita connection.

Finally, consider the one-form 
\begin{equation} 
\Lambda \equiv i\dd \theta_a - A\,.
\end{equation}
Since $\tilde{a} = f'(u)a$, the phase of $a$ shifts as $\theta_{\tilde{a}} = \theta_a + \theta_{f'}$, so that
\begin{equation}\label{eq:lambda-invariance}
\tilde{\Lambda} = i\dd \theta_{\tilde{a}} - \tilde{A} = i\dd \theta_a + i\dd \theta_{f'} - (A + i\dd \theta_{f'}) = \Lambda \, .
\end{equation}
Thus $\Lambda$, and hence $\Omega_1(\chi) = -\tfrac{1}{2\pi i}\Lambda$, is invariant under changes of the ambient coordinate chart, making it a well-defined one-form on any region where the local coordinate $w$ is smoothly specified with a definite phase. Because $w$ itself is extra data rather than part of the intrinsic complex structure of the surface, $\Omega_1(\chi)$ still depends on the choice of $w$, and in particular on its phase.

\subsection{Circle bundle over a Riemann surface}\label{sec:circle-bundle}
We now turn to the identification of the geometry behind the ghost-dilaton insertion. As we saw in~\eqref{eq:A_U1}, $A$ transforms under a holomorphic change of ambient coordinate chart as a $U(1)$ connection, with only the phase of $f'$ entering the transformation. Since $f'$ is the transition function of the holomorphic tangent bundle $T\Sigma$ of the Riemann surface $\Sigma$, discarding its modulus naturally leads us to consider the circle bundle of oriented tangent directions on $\Sigma$.

Specifically, we remove the zero section from $T\Sigma$ and identify nonzero tangent vectors up to positive real rescaling, constructing the circle bundle as the quotient space
\begin{equation}\label{eq:tangent-circle}
    \mathbb{S}(T\Sigma) = (T\Sigma \setminus \{0\})/\mathbb{R}_{>0}\,.
\end{equation}
This is a bundle whose fiber over a point $P \in \Sigma$ is simply the circle of oriented tangent directions at $P$. In an ambient holomorphic chart $z$, we can write a nonzero tangent vector $v = v^z \partial_z \in T_P\Sigma \setminus \{0\}$ in polar coordinates as $v^z = r e^{i\theta}$ ($r > 0$, with $\theta$ defined modulo $2\pi$). The quotient by $\mathbb{R}_{>0}$ drops the radial part $r$, leaving only the angular coordinate $\theta$ to parametrize the circle fiber. The complex structure equips each fiber with a canonical free and transitive $U(1)$ action via phase rotation, $v \mapsto e^{i\alpha} v$ (i.e., $\theta \mapsto \theta + \alpha$), which is globally well-defined because it commutes with both positive real rescalings and holomorphic transition maps. Under a holomorphic change of ambient chart $\tilde{z} = f(z)$, the tangent component transforms as $v^{\tilde{z}} = f'(z) v^z$, so the angular coordinate shifts as $\tilde{\theta} = \theta + \theta_{f'}$ modulo $2\pi$. The resulting transition functions of the circle bundle are $g = f'/|f'| = e^{i\theta_{f'}} \in U(1)$~\eqref{gphase}, matching~\eqref{eq:A_U1} and making $\mathbb{S}(T\Sigma)$ a principal $U(1)$-bundle.

In an ambient holomorphic chart $z$ on an open set $U$, the local coordinate $w$ around $P$ (at $z=u$) selects the nonzero tangent vector $e$, 
\begin{equation}\label{eq:ssectiontangent}
e \equiv \partial_w|_{w=0} = a\,\partial_z \in T_P\Sigma \setminus \{0\}\,.
\end{equation}
Writing $a = |a|e^{i\theta_a}$ with $|a| > 0$, quotienting by $\mathbb{R}_{>0}$ drops the modulus $|a|$ and defines a local section $\hat{e} = [e]$ of $\mathbb{S}(T\Sigma)$. In the chart-induced local trivialization $\mathbb{S}(T\Sigma)|_U \cong U \times S^1$ with coordinates $(u,\bar{u},\theta)$, this section is given explicitly by
\begin{equation*}
    \hat{e}(u,\bar{u}) = \bigl(u,\bar{u},\theta_a(u,\bar{u})\bigr)\,,
\end{equation*}
so that $\theta \circ \hat{e} = \theta_a$ modulo $2\pi$. Pulling back the local vertical one-form $i\dd\theta$ along $\hat{e}$ and using the fact that pullback commutes with $\dd$ then gives
\begin{equation}\label{eq:angle-pullback}
    \hat{e}^*(i\dd\theta) = i\dd(\theta \circ \hat{e}) = i\dd\theta_a = \frac{1}{2}\left(\frac{\dd a}{a} - \frac{\dd\bar{a}}{\bar{a}}\right) = \frac{1}{2}\dd\log\frac{a}{\bar{a}}\,.
\end{equation}

Having identified the local coordinate $w$ with a section $\hat{e}$ of $\mathbb{S}(T\Sigma)$, we now lift the local dilaton connection one-form $A$ to a connection one-form on the total space. Letting $\pi \colon \mathbb{S}(T\Sigma) \to \Sigma$ denote the bundle projection, we define a $\mathfrak{u}(1) = i\mathbb{R}$-valued one-form $\omega$ on $\mathbb{S}(T\Sigma)|_U$ by
\begin{equation}\label{eq:connection-form}
    \omega = i\dd\theta - \pi^* A\,.
\end{equation}
Under a holomorphic change of ambient chart $\tilde{z} = f(z)$, the shifts $\tilde{\theta} = \theta + \theta_{f'}$ and $\tilde{A} = A + i\dd\theta_{f'}$ from~\eqref{eq:A_U1} cancel identically,
\begin{equation*}
    i\dd\tilde{\theta} - \pi^*\tilde{A} = i\dd(\theta + \theta_{f'}) - \pi^*(A + i\dd\theta_{f'}) = i\dd\theta - \pi^* A\,,
\end{equation*}
so $\omega$ is a globally well-defined one-form on $\mathbb{S}(T\Sigma)$. Moreover, $\omega$ is invariant under the $U(1)$ fiber action $\theta \mapsto \theta + \alpha$ (constant $\alpha$) and evaluates to $\omega(\partial_\theta) = i$ on the vertical generator $\partial_\theta$. It is therefore a principal $U(1)$ connection one-form on $\mathbb{S}(T\Sigma)$, with $-A$ serving as its local gauge potential in the chart trivialization $\theta = 0$ and curvature two-form $F = -\dd A$ (satisfying $\dd\omega = \pi^* F$). Pulling $\omega$ back along the local section $\hat{e}$ (for which $\pi \circ \hat{e} = \mathrm{id}_U$) and using~\eqref{eq:angle-pullback} then directly reproduces $\Lambda$:
\begin{equation}\label{eq:Lambda-pullback}
    \hat{e}^*\omega = \hat{e}^*(i\dd\theta) - (\pi \circ \hat{e})^*A = i\dd\theta_a - A = \Lambda\,,
\end{equation}
and hence $\Omega_1(\chi) = -\tfrac{1}{2\pi i}\hat{e}^*\omega$ and $\Omega_2(D) = -\dd\Omega_1(\chi) = \tfrac{1}{2\pi i}F = -\tfrac{i}{2\pi}F$.

\subsection{The relative Chern number}
With the dilaton  connection $A$ and the section $\hat{e}$ identified on $\mathbb{S}(T\Sigma)$, we can now relate the dilaton integral to the topology of this bundle. Principal $U(1)$-bundles over $\Sigma$ are classified by the
first Chern class of the associated complex line bundle,
a degree-two integral cohomology class in
$H^2(\Sigma;\mathbb{Z})$~\cite{Milnor:1974,Bott:1982}. For a surface with boundary and a prescribed boundary trivialization to be discussed later, the corresponding classification is by the relative first Chern class in $H^2(\Sigma,\partial\Sigma;\mathbb Z)$. 

For the circle bundle $\mathbb{S}(T\Sigma)$, the associated complex line bundle $L$ in the fundamental (charge $+1$) representation is isomorphic to the holomorphic tangent bundle $T\Sigma$. Let $e_z$ denote the local frame of $L$ induced by
the section $[\partial_z]$ of $\mathbb{S}(T\Sigma)$.
Under a holomorphic change of coordinates $\tilde z=f(z)$,
we have $e_{\tilde z}=e^{-i\theta_{f'}}e_z$.
Consequently, the local component $v$ of a section $v e_z$
transforms as
\begin{equation}\label{eq:frame-rotation}
    v \to e^{i\theta_{f'}} v \, .
\end{equation}
The induced covariant derivative $\nabla$ on the line bundle $L$ takes the form
\begin{equation}\label{eq:covariant-derivative}
    \nabla v = (\dd - A) v \, .
\end{equation}
Its covariance under~\eqref{eq:frame-rotation} requires the connection to transform as
\begin{equation}\label{eq:potential-rotation}
    A \to A + i\dd\theta_{f'} \, ,
\end{equation}
matching the transformation law~\eqref{eq:A_U1} of the dilaton connection. Its curvature is $F_\nabla = \nabla^2 = -\dd A$, and the first Chern number of the circle bundle on a closed surface~\cite{Nakahara:2003} is given by
\begin{equation}\label{eq:chern-number}
    c_1(A) = -\frac{1}{2\pi i} \int_{\Sigma} F_\nabla = \frac{1}{2\pi i} \int_{\Sigma} \dd A \, .
\end{equation}
An important property of Chern numbers is that they do not depend on the choice of connection. For any two connections $A_1$ and $A_2$ on the same $U(1)$-bundle, their difference $S_{12} \equiv A_1 - A_2$ is a globally well-defined one-form on $\Sigma$ (as the inhomogeneous shifts in~\eqref{eq:potential-rotation} cancel), giving
\begin{equation}\label{eq:chern-difference}
    c_1(A_1) - c_1(A_2) = \frac{1}{2\pi i} \int_\Sigma \dd S_{12} \, .
\end{equation}
This term vanishes by Stokes' theorem if $\Sigma$ is compact without boundary, but requires a boundary prescription when $\partial\Sigma$ is nonempty. A standard condition is to fix a trivialization of the bundle restricted to $\partial\Sigma$. The trivialization of $L$ on the boundary is
\begin{equation}\label{eq:boundary-frame}
\tau : L|_{\partial\Sigma} \to \partial\Sigma \times \mathbb{C} \, ,
\end{equation}
and it is equivalent to choosing a non-vanishing section $s_\tau : \partial\Sigma \to L$. Now we can write the invariant Chern number for the line bundle as
\begin{equation}\label{eq:relative-chern-curvature}
c_1(A, \tau) = \frac{1}{2\pi i} \left(\int_\Sigma -F_\nabla - \int_{\partial\Sigma} A^\tau\right) ,
\end{equation}
where $A^\tau$ is the connection in the boundary frame selected by $\tau$: $\nabla s_\tau = -A^\tau s_\tau$. For a boundary frame $s_\tau$ related to a local bulk frame $s$ by $s_\tau = e^{i\theta} s$, where both are frames of $L$ induced by sections of $\mathbb{S}(T\Sigma)$, the bulk connection $\nabla s = -A s$ gives $A^\tau = -i\dd\theta + A$. With this, we can write the relative first Chern number as
\begin{equation}\label{eq:relative_chern}
c_1(A, \tau) = \frac{1}{2\pi i} \left(\int_\Sigma \dd A + \int_{\partial\Sigma} (i\dd \theta - A)\right) \, ,
\end{equation}
where the boundary integrand $i\dd\theta - A = -A^\tau$ is globally well-defined along $\partial\Sigma$. For a fixed boundary trivialization $\tau$, this relative Chern number is independent of the choice of connection on the bundle. 

We now apply~\eqref{eq:relative_chern} to the excised surface $\Sigma = \Sigma_{g,n}\setminus \bigcup_{i=1}^n D_i$ with boundary $\partial\Sigma = -\sum_{i=1}^n \partial D_i$ (each $\partial D_i$ oriented counterclockwise around $P_i$). Up to an overall minus sign, the bulk and boundary terms in~\eqref{eq:relative_chern} match the dilaton and $\chi$ insertions in~\eqref{eq:amplitude-factor} (given in~\eqref{eq:omega_connection} and~\eqref{eq:omega1_phase}). All that remains is to identify the boundary trivialization $\tau$ selected by the plumbing construction used to insert $\chi$.

\subsection{The boundary trivialization from the plumbing construction}
\begin{figure}[t]
    \centering
    \includegraphics[width=0.9\linewidth]{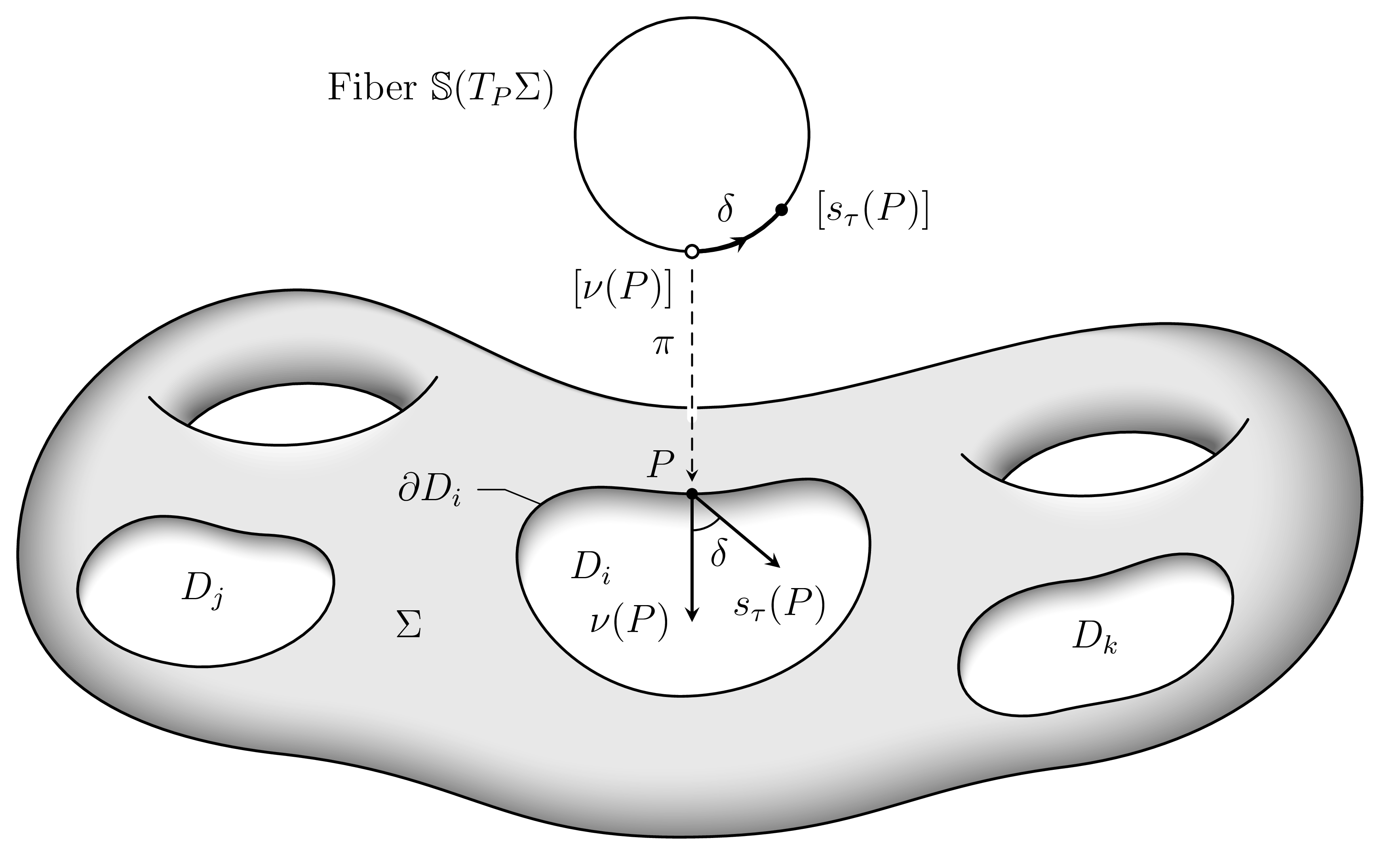}
    \caption{The upper circle is the fiber $\pi^{-1}(P)=\mathbb{S}(T_P\Sigma)$
of the natural projection $\pi\colon\mathbb{S}(T\Sigma)\to\Sigma$
at $P\in\partial D_i$. The outward normal
    $\nu(P)=-u_i\partial_{z_i}$ and the plumbing frame
    $s_\tau(P)=a_\tau\partial_{z_i}$ differ by the constant
    angle $\delta=\arg(\alpha/w_3^{(0)})$.}
    \label{fig:plumbing-seam}
\end{figure}

On each $\partial D_i$, where $\Sigma$ meets the plumbing region $\mathcal{F}^{(D)}_{g,n+1}$, let $w_3$ be the sewing coordinate on the three-punctured sphere $\mathcal{V}'_{0,3}$~\cite{Sen:1993ic} and $w$ the fixed local coordinate around the $\chi$ state. We sew the circle $\abs{w_3} = 1$ to the boundary $\partial D_i$ ($\abs{z_i} = 1$) of the coordinate disc at $P_i$ via $z_i w_3 = e^{i\varphi}$ ($\varphi \in [0,2\pi)$). Near $w=0$, we expand $w_3(w) = w_3^{(0)} + \alpha\,w + \cdots$ with constants $w_3^{(0)}, \alpha \neq 0$, where $|{w_3^{(0)}}| = 1$ because $\chi$ is inserted on the seam $\abs{w_3} = 1$. Substituting into the sewing relation gives
\begin{equation}\label{eq:plumbing-frame}
z_i(w;\varphi) = \frac{e^{i\varphi}}{w_3(w)} = \underbrace{\frac{e^{i\varphi}}{w_3^{(0)}}}_{u_i(\varphi)} + \underbrace{\left(-\frac{\alpha}{(w_3^{(0)})^2}\,e^{i\varphi}\right)}_{a_\tau(\varphi)}\,w + \cdots \, .
\end{equation}
Here $u_i(\varphi)$ parametrizes the position of $\chi$ along $\partial D_i$. Recall that a local coordinate defines a section of $T\Sigma$ via its first derivative~\eqref{eq:ssectiontangent} and, upon passing to the quotient, a section of the circle bundle $\mathbb{S}(T\Sigma)$~\eqref{eq:angle-pullback}. Accordingly, the first-order coefficient in~\eqref{eq:plumbing-frame} fixes a non-vanishing tangent vector field $s_\tau = a_\tau\partial_{z_i}$ along $\partial D_i$ whose equivalence class $[s_\tau]$ is a section of
$\mathbb{S}(T\Sigma)|_{\partial D_i}$ that provides the boundary trivialization $\tau$ with $\theta = \theta_{a_\tau}$. From~\eqref{eq:plumbing-frame}, the ratio
\begin{equation}
\frac{a_\tau(\varphi)}{-u_i(\varphi)} = \frac{\alpha}{w_3^{(0)}}\,,
\end{equation}
is a nonzero constant along each $\partial D_i$. Because $\nu \equiv -u_i\partial_{z_i}$ points radially into the excised disc $D_i$, it defines the outward normal frame to $\Sigma$. As illustrated in Fig.~\ref{fig:plumbing-seam}, the plumbing frame $s_\tau$ differs from $\nu$ by the constant angle $\delta = \arg(\alpha/w_3^{(0)})$ (up to positive rescaling), i.e., $s_\tau \sim e^{i\delta}\nu$ in $\mathbb{S}(T\Sigma)|_{\partial D_i}$.
Hence, up to homotopy, the plumbing frame is simply the outward normal frame.

We have now determined all the geometric ingredients that enter the dilaton insertion: the principal $U(1)$-bundle $\mathbb{S}(T\Sigma)$, the dilaton connection $A$, and the boundary trivialization $\tau$ selected by plumbing. Putting them together via~\eqref{eq:omega_connection} and~\eqref{eq:omega1_phase} (with $\Omega_1(\chi) = -\frac{1}{2\pi i}(i\dd\theta_{a_\tau} - A)$), we can rewrite Eq.~\eqref{eq:relative_chern} as
\begin{equation}\label{eq:relative-insertion}
    -c_1(A,\tau) = \int_{\Sigma} \Omega_2(D) + \int_{\partial\Sigma} \Omega_1(\chi) = \int_{\Sigma_{g,n}\setminus\cup_i D_i} \Omega_2(D) - \sum_{i=1}^n \oint_{\partial D_i} \Omega_1(\chi) \, ,
\end{equation}
establishing that the dilaton and $\chi$ insertions together compute a topological quantity independent of the local coordinate choice.

To show that $c_1(A,\tau)$ is the Euler characteristic, we note that the first Chern class of a complex line bundle is the Euler class of its underlying oriented 2D real bundle~\cite{Milnor:1974,Bott:1982}. The oriented real bundle for us is the real tangent bundle. With the outward normal framing, the relative Euler number is the Euler characteristic of $\Sigma$~\cite{Milnor:1974,Bott:1982}. We therefore find
\begin{equation}\label{eq:euler-characteristic}
    c_1(A,\tau) = \chi(\Sigma) = 2-2g-n \, .
\end{equation}
Combining~\eqref{eq:relative-insertion} and~\eqref{eq:euler-characteristic} and substituting into~\eqref{eq:amplitude-factor} give the on-shell dilaton theorem,
\begin{equation}\label{eq:on-shell-dilaton}
    A_D(V_1,\ldots,V_n) = (2g-2+n)\,A(V_1,\ldots,V_n) \, .
\end{equation}
The same argument holds for the interaction vertices in string field theory, as discussed below Eq.~\eqref{eq:amplitude-factor}. Provided the requisite sewing identities hold, one can then
follow~\cite{Bergman:1994qq} to construct a nonlinear field
redefinition whose effect is to insert the dilaton and the
corresponding $\chi$ state into the vertices.

\section{The superstring dilaton}\label{sec:superstring}
In this section, we study the superghost-dilaton operator~\eqref{eq:super-dilaton} raised to picture $(0,0)$ and resolve the sign puzzle. Our conventions, including the definitions of the BRST operator and the picture-changing operators (PCOs) in superstring theory, follow~\cite{Mamade:2025jbs}.

The action of the zero modes $\mathcal{X}_0, \bar{\mathcal{X}}_0$ of the PCOs~(\cite{Mamade:2025jbs}, Eq.~2.38) on the dilaton vertex operator~\eqref{eq:super-dilaton} gives
\begin{equation}\label{eq:zero-picture}
  \begin{split}
    D^{(0,0)} &= -\Bigl(\tfrac{1}{2}c\,\partial^2 c + e^{\phi}T^m_F\eta c + \partial(\partial\eta\, e^{2\phi})\eta + \partial\eta\, e^{2\phi}\eta b c + \tfrac{1}{2}\partial^2(\eta\, e^{2\phi})\eta - \partial(\eta\, e^{2\phi}\, b)\eta c\Bigr) \\
    &\quad + \Bigl(\tfrac{1}{2}\bar{c}\,\bar{\partial}^2\bar{c} + e^{\bar{\phi}}\bar{T}^m_F\bar{\eta}\bar{c} + \bar{\partial}(\bar{\partial}\bar{\eta}\, e^{2\bar{\phi}})\bar{\eta} + \bar{\partial}\bar{\eta}\, e^{2\bar{\phi}}\bar{\eta}\bar{b}\bar{c} + \tfrac{1}{2}\bar{\partial}^2(\bar{\eta}\, e^{2\bar{\phi}})\bar{\eta} - \bar{\partial}(\bar{\eta}\, e^{2\bar{\phi}}\,\bar{b})\bar{\eta}\bar{c}\Bigr)\,.
  \end{split}
\end{equation}

\medskip
\noindent
Using the superstring BRST operator $Q$ (\cite{Mamade:2025jbs}, Eq.~2.37), we find the primitive $\chi^{(-1,-1)}$ to be
\begin{equation}\label{eq:super-primitive}
  \chi^{(-1,-1)} = -\tfrac{1}{2}(\partial c - \bar{\partial}\bar{c})\, c\,\partial\xi\, e^{-2\phi}\,\bar{c}\,\bar{\partial}\bar{\xi}\, e^{-2\bar{\phi}}\,, \quad \text{such that} \quad D^{(-1,-1)} = -Q\chi^{(-1,-1)}\,.
\end{equation}
We see that, like the bosonic ghost-dilaton, the superstring ghost-dilaton is not pure gauge, since $\chi^{(-1,-1)}$ is not in the restricted space (it is not annihilated by $b_0-\bar b_0$ due to the factor $\partial c - \bar{\partial}\bar{c}$).

Picture-raising $\chi^{(-1,-1)}$, we obtain
\begin{equation}\label{eq:raised-primitive}
  \chi^{(0,0)} = \mathcal{X}_0\bar{\mathcal{X}}_0\chi^{(-1,-1)} = -\tfrac{1}{2}(\partial c - \bar{\partial}\bar{c}) + (c\,\partial\phi - \bar{c}\,\bar{\partial}\bar{\phi}),  \quad \text{such that} \quad D^{(0,0)} = -Q\chi^{(0,0)}\,.
\end{equation}
From the action of the BRST operator, we have
\begin{equation}
  Q(c\,\partial\phi) = c\,\partial^2 c + \cdots\,.
\end{equation}
We thus see that the sign difference of the picture-$(0,0)$ superghost-dilaton relative to the bosonic dilaton is due to the BRST-exact term $-Q(c\,\partial\phi - \bar{c}\,\bar{\partial}\bar{\phi})$. Because $c\,\partial\phi - \bar{c}\,\bar{\partial}\bar{\phi}$ lies in the restricted small Hilbert space (annihilated by $b_0-\bar{b}_0$ and $L_0-\bar{L}_0$), such BRST-exact terms decouple from on-shell amplitudes under a consistent moduli-space integration prescription incorporating vertical integration and control of degeneration boundaries~\cite[\S 6]{Sen:2015hia}. Dropping such terms from the outset simplifies the computation. The shifted superstring dilaton representative we insert in the amplitude becomes
\begin{equation}
  Q\bigl(\tfrac{1}{2}(\partial c - \bar{\partial}\bar{c})\bigr) = \tfrac{1}{2}\bigl(c\,\partial^2 c - \bar{c}\,\bar{\partial}^2\bar{c}\bigr) + \cdots\,,
\end{equation}
where the dots denote purely superghost terms (with no $c$ or $\bar{c}$ ghosts) and are annihilated by the pair of $b$-ghost insertions associated with the dilaton position. The resulting insertions of this shifted representative and $-\tfrac{1}{2}(\partial c - \bar{\partial}\bar{c})$ then yield the forms $\Omega_2(D)$ and $\Omega_1(\chi)$ with the same signs as in the bosonic case.

With these forms matching the bosonic ones, we can, in principle, adapt the bosonic geometric argument directly, up to complications related to PCO insertions. In fact, it has been proven in~\cite{Belopolsky:1997} that using metric-induced local coordinates results in the integral of the curvature of the super Riemann surface, and we expect that arbitrary local coordinates similarly define an appropriate bundle over the super Riemann surface.

However, the subtleties of picture operations and superghost zero modes cannot be ignored. For instance, adding $\tfrac{1}{2}Q(c\,\partial\phi - \bar{c}\,\bar{\partial}\bar{\phi})$ to $D^{(0,0)}$ cancels the $c\,\partial^2 c - \bar{c}\,\bar{\partial}^2\bar{c}$ term. At first sight this suggests the dilaton insertion vanishes, since the remaining terms contain at most one $c$ or $\bar{c}$ and are annihilated by the pair of $b$-ghost insertions. This naive argument ignores the dependence on the PCO locations, which cannot be held fixed globally over moduli space. Moreover, the corresponding shifted operator, $-\tfrac{1}{2}(\partial c - \bar{\partial}\bar{c}) + \tfrac{1}{2}(c\,\partial\phi - \bar{c}\,\bar{\partial}\bar{\phi})$, leaves behind $\partial\phi$ and $\bar{\partial}\bar{\phi}$ terms, so its antighost-contracted insertion is not a $c$-number. Collisions with the PCOs and vertical integration are then expected to supply compensating contributions that restore the contribution required by the dilaton theorem. More generally, these subtleties require a more careful analysis, as the explicit torus one-point calculation~\cite{Sen:2026} in the odd--odd spin structure gave a result inconsistent with the dilaton theorem.

\section*{Acknowledgments}\label{sec:acknowledgments}
We thank Barton Zwiebach for initial collaboration, useful discussions, and comments on the draft. We also thank Ashoke Sen for raising the questions about the sign puzzle of the superstring dilaton state and for useful conversations.
The work is supported by the MIT Department of Physics. 

\paragraph{AI Use Disclosure.}
We acknowledge the use of GPT-6.3 Astra and Gemini 4 Neon for proofreading and language editing. GPT-6.3 Astra was particularly useful for streamlining the presentation in Section~\ref{sec:circle-bundle} and assisting with the preparation of Fig.~\ref{fig:plumbing-seam}. All mathematical derivations, results, and final text were independently verified by the author, who takes full responsibility for the content of this manuscript.

\bibliographystyle{JHEP}
\bibliography{biblio}

\end{document}